\documentclass[twocolumn]{aastex701}

\usepackage{relsize}

\definecolor{darkgreen}{rgb}{0.13, 0.55, 0.13}

\usepackage[autostyle]{csquotes}
\usepackage{enumitem}
\setlist[enumerate]{noitemsep}
\usepackage{subfiles}
\usepackage{soul}

\usepackage{float}
\graphicspath{{./}{Plots}}
\usepackage{amsmath}

\usepackage{multirow}
\usepackage{booktabs}

\usepackage{orcidlink}

\begin{document}

\title{Estimating the Progenitor Mass of the N157B Supernova Remnant}
\shortauthors{Cruz-Cruz et al.}

\author[0000-0002-7260-8774]{Elvira Cruz-Cruz} 
\affiliation{Department of Astronomy, The Ohio State University, 140 W. 18th Ave., Columbus, OH 43210, USA}
\affiliation{Center for Cosmology and AstroParticle Physics, The Ohio State University, 191 W. Woodruff Ave., Columbus, OH 43210, USA}
\email{cruz-cruz.1@buckeyemail.osu.edu}
\correspondingauthor{Elvira Cruz-Cruz}

\author[0000-0002-1790-3148]{Laura A. Lopez} 
\affiliation{Department of Astronomy, The Ohio State University, 140 W. 18th Ave., Columbus, OH 43210, USA}
\affiliation{Center for Cosmology and AstroParticle Physics, The Ohio State University, 191 W. Woodruff Ave., Columbus, OH 43210, USA}
\email{lopez.513@osu.edu}

\author[0000-0003-1560-001X]{Jennifer A. Rodriguez} 
\affiliation{Department of Astronomy, The Ohio State University, 140 W. 18th Ave., Columbus, OH 43210, USA}
\affiliation{Center for Cosmology and AstroParticle Physics, The Ohio State University, 191 W. Woodruff Ave., Columbus, OH 43210, USA}
\email{rodriguez.1392@osu.edu}

\author[0000-0002-2644-0077]{Sebastian Lopez} 
\affiliation{School of Earth and Space Exploration, Arizona State University, Tempe, AZ 85287, USA}
\email{slope225@asu.edu}

\author[0000-0002-7643-0504]{Tyler Holland-Ashford}
\affiliation{Astrophysics Science Division, NASA Goddard Space Flight Center Greenbelt, MD 20771, USA}
\email{tyler.e.holland-ashford@nasa.gov}

\author[0000-0003-2558-3102]{Enrico Ramirez-Ruiz} 
\affiliation{Department of Astronomy and Astrophysics, University of California, Santa Cruz, CA 95064, USA}
\email{enrico@ucolick.org}

\author[0000-0002-4449-9152]{Katie Auchettl}
\affiliation{School of Physics, University of Melbourne, Parkville, VIC 3010, Australia}
\affiliation{OzGrav: The ARC Centre of Excellence for Gravitational Wave Discovery, Melbourne VIC 3010, Australia}
\email{katie.auchettl@gmail.com}

\begin{abstract}

We present a detailed analysis of the 2~Ms Chandra broad-band observations ($0.5~\text{keV}-7.0 ~\text{keV}$) toward N157B, a supernova remnant (SNR) with a pulsar wind nebula (PWN) located in 30 Doradus, a giant star-forming region in the Large Magellanic Cloud (LMC). By fitting spectra from regions north and south of the PWN with shocked plasma models, we measure the O, Ne, Mg, and Si abundances of the X-ray emitting ejecta. We derive O/Si, Mg/Si, and Ne/Si ejecta mass ratios and compare them with the nucleosynthetic yields of the neutrino-driven explosion models from \citet{Sukhbold2016ApJ}, which suggest that this SNR arose from a progenitor with a zero-age main-sequence (ZAMS) mass of $17.3-21.6\,M_{\odot}$ (with the mass range set by the progenitor masses used in the models). These results provide an observational benchmark for models of massive-star evolution and supernova outcomes in a low-metallicity, intensely star-forming environment.

\end{abstract}

\section{Introduction} 
\label{sec:intro}
Core-collapse supernovae (CCSNe) are explosive deaths of massive stars ($\gtrsim$8~$M_{\sun}$) that leave behind a supernova remnant (SNR) and a compact object, either a neutron star or a black hole \citep[e.g.,][]{Eldridge2004ProgCCSNe, Smartt12009,Sukhbold2016ApJ}. SNRs can probe the final stages of massive stellar evolution, SN explosion mechanisms, and compact-object formation \citep{Janka2007theoryCCSNe,Leonardprogccsne2011, Vink2012SNRsXray,LopezFesen2018}. As the supernova ejecta interacts with the surrounding interstellar medium (ISM), shock-heated plasma produces emission across the electromagnetic spectrum, revealing both the physical conditions of the remnant and the nucleosynthetic products from the explosion \citep{Lopez2019, Vink2012SNRsXray}. 

\begin{figure*}[t]
    \centering
    \includegraphics[width=1\linewidth]{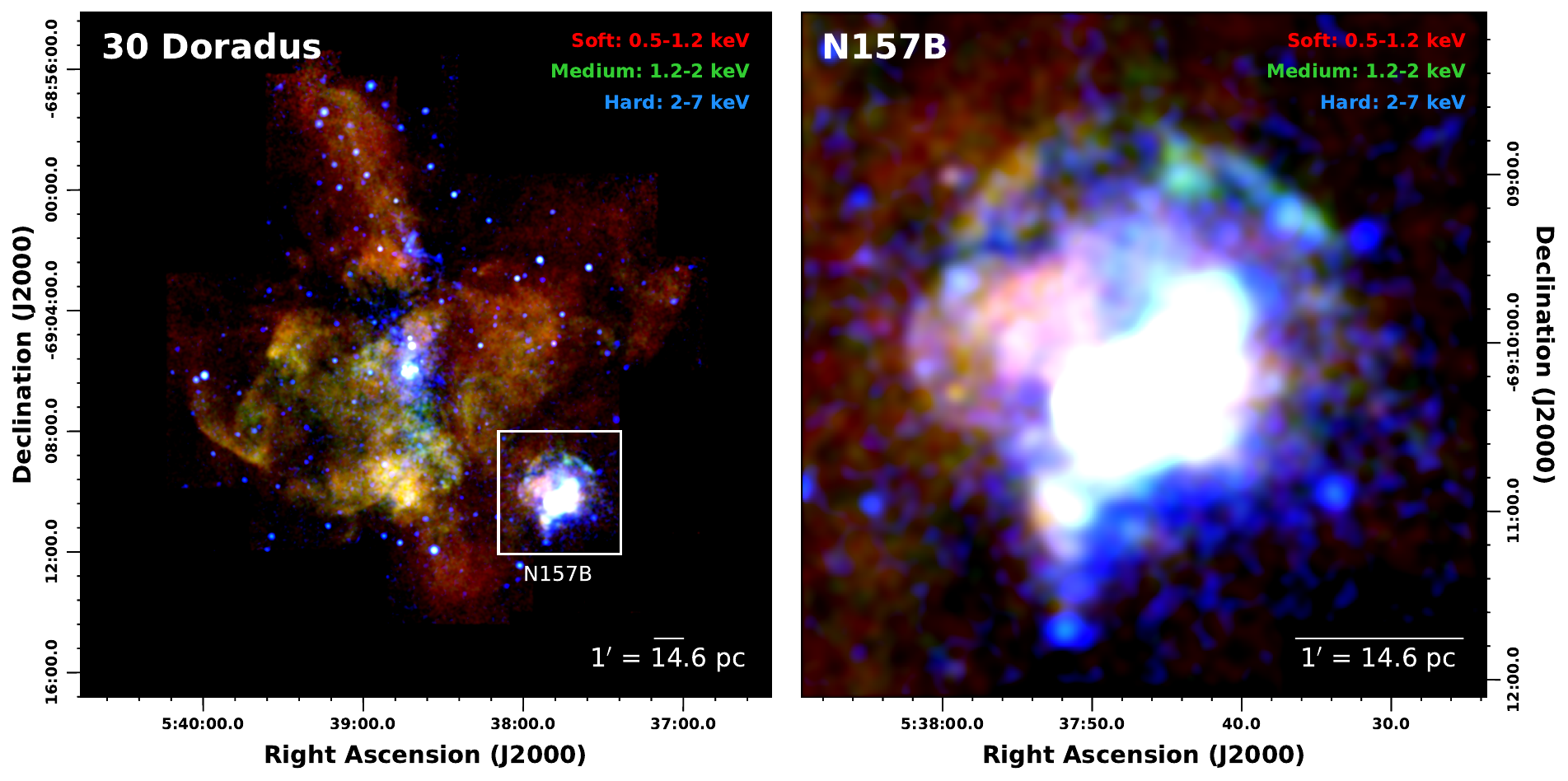}
    \caption{Combined, exposure-corrected, 2~Ms Chandra X-ray image of 30 Doradus (left) and a zoom-in on N157B (right), covering the full $0.5-7.0 \text{ keV}$ band with soft X-rays in red ($0.5-1.2$ keV), medium X-rays in green ($1.2-2.0$ keV), and hard X-rays in blue ($2.0-7.0$ keV). The images are smoothed ($3 \times 3$ pixel $\approx$ 1.5\arcsec $\times$ 1.5 \arcsec\ Gaussian kernel). 
    The PWN dominates the emission from N157B, but the SNR ejecta produces significant emission at larger radii out to the SNR shell. $1 \text{ arcmin}$ corresponds to $14.6\text{ pc}$, assuming a distance of $49.6\pm0.5\text{ kpc}$ to the LMC \citep{Pietrzynski2019}. North is up, and east is left. }
    \label{fig:xraycombined}
\end{figure*}

CCSNe synthesize large quantities of $\alpha$-elements, such as oxygen (O), neon (Ne), magnesium (Mg), silicon (Si), and sulfur (S) \citep{Woosley2002}. In young and intermediate-age SNRs, shock-heated ejecta can produce prominent X-ray emission lines from these elements, enabling measurements of their elemental abundances \citep{Vink2012SNRsXray}. The predicted nucleosynthetic yields of these elements vary with progenitor mass and pre-supernova structure, as well as with the adopted explosion prescription. Therefore, abundance ratios derived from X-ray spectral modeling of the SN ejecta's thermal X-ray emission can be compared with CCSN yield calculations to place model-dependent constraints on the zero-age main-sequence (ZAMS) mass of the progenitor \citep{Hughes1995, LLopez2013, Auchettl2015, Sukhbold2016ApJ, Katsuda2018}. 

N157B, also known as 30 Dor B, is a young SNR located in the massive star-forming region 30 Doradus (30 Dor; see Figure~\ref{fig:xraycombined}) \citep{YChen2006N157BChandraACISSpec, WChen202330DorB, Townsley2024X-rayTREX30DorN157B} within the Large Magellanic Cloud (LMC) that is about $49.6\pm0.5\text{ kpc}$ away \citep{Pietrzynski2019}. N157B is a valuable target for investigating the nucleosynthetic products of its progenitor because its shock-heated, metal-rich ejecta produce detectable thermal X-ray line emission, while the associated pulsar establishes a core-collapse origin. The pulsar, PSR J0537$-$6910, has a characteristic spin-down age of approximately $\sim5000$ yr, which is commonly adopted for the SNR age \citep{Wang1998N157BAge, Marshall1998Pulsardetect, Wang2001PWNdetect, YChen2006N157BChandraACISSpec, WChen202330DorB}. N157B has been studied across multiple wavelengths, from radio \citep{LazendicRadio2000} to TeV gamma-ray energies \citep{HESS2012}. Early radio and optical observations identified N157B as an SNR candidate based on its non-thermal radio emission and its high radio-to-optical emission ratio \citep{LeMarne1968, MathewsonClarke1973a, LazendicRadio2000}. \citet{Danziger1981} used optical spectroscopy to find $[SII]/H\alpha > 0.7$ , above the $[SII]/H\alpha > 0.4$ limit that is characteristic of shock-heating in SNRs (e.g., \citealt{Long2018}). Einstein observations \citep{GiacconiEinstein1980} detected bright soft X-ray emission from N157B, further supporting its identification as a young, X-ray-bright SNR \citep{LongHelfand1979}. The central pulsar powers the bright, non-thermal PWN detected in both X-ray and TeV gamma-ray energies \citep{Marshall1998Pulsardetect, Wang2001PWNdetect, YChen2006N157BChandraACISSpec, HESS2012}. N157B is near the OB association LH 99 (also known as NGC 2060) \citep{Chu199230DorBechelleobs} which contains 71 young massive stars (47 stars $>15 M_{\odot} \text{ up to } 200 M_{\odot}$) that have an average age of $5.7 \text{ Myr}$ \citep{Schneider2018}. Due to LH 99's physical proximity, the presence of a young stellar population in the surrounding region, and the photoionization of the HII region by OB stars, N157B's SN progenitor has been suggested to be a massive star from LH 99 \citep{Chu1997}. However, a physical association has not been conclusively established, and a main-sequence lifetime of 5.7~Myr would suggest a $\sim$38~$M_{\odot}$ progenitor (assuming that main-sequence lifetime $\tau_{\rm MS} \propto M^{-3}$, where $M$ is the progenitor mass), much greater than the progenitor mass indicated by the abundance ratios in this and in previous work.

X-ray studies have identified both thermal and non-thermal X-ray components within N157B \citep{Chu199230DorBechelleobs, YChen2006N157BChandraACISSpec, WChen202330DorB, Townsley2024X-rayTREX30DorN157B}. The non-thermal emission is dominated by the PWN, whereas the thermal emission includes contributions from shock-heated plasma including metal-enriched SN ejecta. Using a 48\,ks Chandra observation,  \cite{YChen2006N157BChandraACISSpec} identified metal-enriched ejecta with enhanced abundances of O, Ne, Mg, and Si. They derived elemental mass ratios relative to Mg (e.g., O/Mg, Ne/Mg, and Si/Mg) and compared them with low-metallicity CCSN nucleosynthetic yields from models by \cite{Thielmann1996} and \cite{Woosley1995}, estimating an inferred model-dependent progenitor mass of $\geq20 M_{\odot}$. 

More recent work has explored the complex environment surrounding N157B. \cite{WChen202330DorB} investigated the X-ray morphology and kinematic properties of N157B while testing the effectiveness of current multiwavelength SNR diagnostics to constrain the origin and evolutionary history of the remnant. They combined the archival deep 2~Ms Chandra X-ray data from the \textit{Tarantula -- Revealed by X-rays} program \citep[T-ReX, PI: L. Townsley, ][]{Townsley2024X-rayTREX30DorN157B} with optical echelle observations from \cite{Chu199230DorBechelleobs}, HST $H\alpha$ images \citep{Sabbi2013, Sabbi2016}, and ground-based narrow band imaging from MOSAIC and MCELS to analyze the $[\rm{S\,II}]/H\alpha$ ratio and to study the correlation between the high velocity shocked gas and the diffuse X-ray emission. They found evidence for high-velocity gas structures associated with the X-ray bright shell, identifying two high-speed cloudlets in association with the central bright region of X-rays (velocity offset of 100$-$200 km~s$^{-1}$) in a dense ISM and within the extended X-ray shell in a less dense ISM (velocity offset of $<100\text{ km s}^{-1}$). \cite{WChen202330DorB} suggested that the observed X-ray-bright structures may reflect at least two SN events, including an earlier explosion and the event that produced PSR J0537$-$6910 and N157B.

Using the deep Chandra data, \cite{Townsley2024X-rayTREX30DorN157B} performed spatially-resolved spectral modeling of the diffuse X-ray emission in and around N157B using three thermal components, a power law, and $\sim10$ Gaussian components to different emission lines. The latter features could be due to charge exchange (CX), which has been seen in other SNRs, such as the Cygnus Loop, SNR G296.1$-$0.5, and N132D \citep{Katsuda2011, Tanaka2022, Gu2025} and in starburst galaxies \citep{Tsuru2007, Townsley2011, Konami2011, Liu2011, CumbeeM822016, LopezLA2020CXStarburst, SebsLopez2023CXStarburst, PorrazBarrera2024CXStarburst}. They also found an Fe K$\alpha$ fluorescence line at 6.38 keV, which they interpreted as likely arising from massive colliding-wind binaries within the associated LH 99 stellar cluster.  

Previous studies identified metal-enriched ejecta and obtained preliminary, model-dependent constraints on the progenitor mass of N157B using shorter X-ray observations and earlier CCSN yield calculations. The 2~Ms Chandra dataset provides substantially improved photon statistics, enabling more precise constraints on the abundances in selected ejecta-dominated regions of key $\alpha$-elements (O, Ne, Mg, and Si). We compare our measured ejecta mass ratios to the CCSN nucleosynthetic yields of \cite{Sukhbold2016ApJ}'s models (N20, W18, and Z9.6), who exploded a grid of non-rotating, solar-metallicity stars from $9-120 M_{\odot}$ in 1D using neutrino-driven central engines calibrated to SN 1987A. We use their two main calibrations: N20, based on a $20 M_{\odot}$ blue supergiant progenitor, and W18, based on a rotating $18 M_{\odot}$ blue supergiant. For lower-mass progenitors that are $9-12 M_{\odot}$, the engine is instead calibrated to the low-energy Crab supernova using a $9.6 M_{\odot}$ progenitor, Z9.6. 

In Section \ref{sec:obs}, we describe the observations and data reduction process used in this study. Section \ref{sec:spectralanalysis} outlines spectral analysis methods. Section \ref{sec:results} presents the results of the spectral fitting and our estimates of the progenitor mass. Section \ref{sec:discussion} discusses the implications for the progenitor mass, the remnant properties and environment, and future work on N157B. 

Throughout this paper, we adopt a distance of $49.6\pm0.5\text{ kpc}$ to N157B, measured by \cite{Pietrzynski2019}, which is consistent with the assumed distance to 30 Doradus of \cite{Townsley2024X-rayTREX30DorN157B} and \cite{Rodriguez2026}. At this distance, $1'$ is about $14.6\text{ pc}$.

\begin{figure}
    \centering
    \includegraphics[width=1\linewidth]{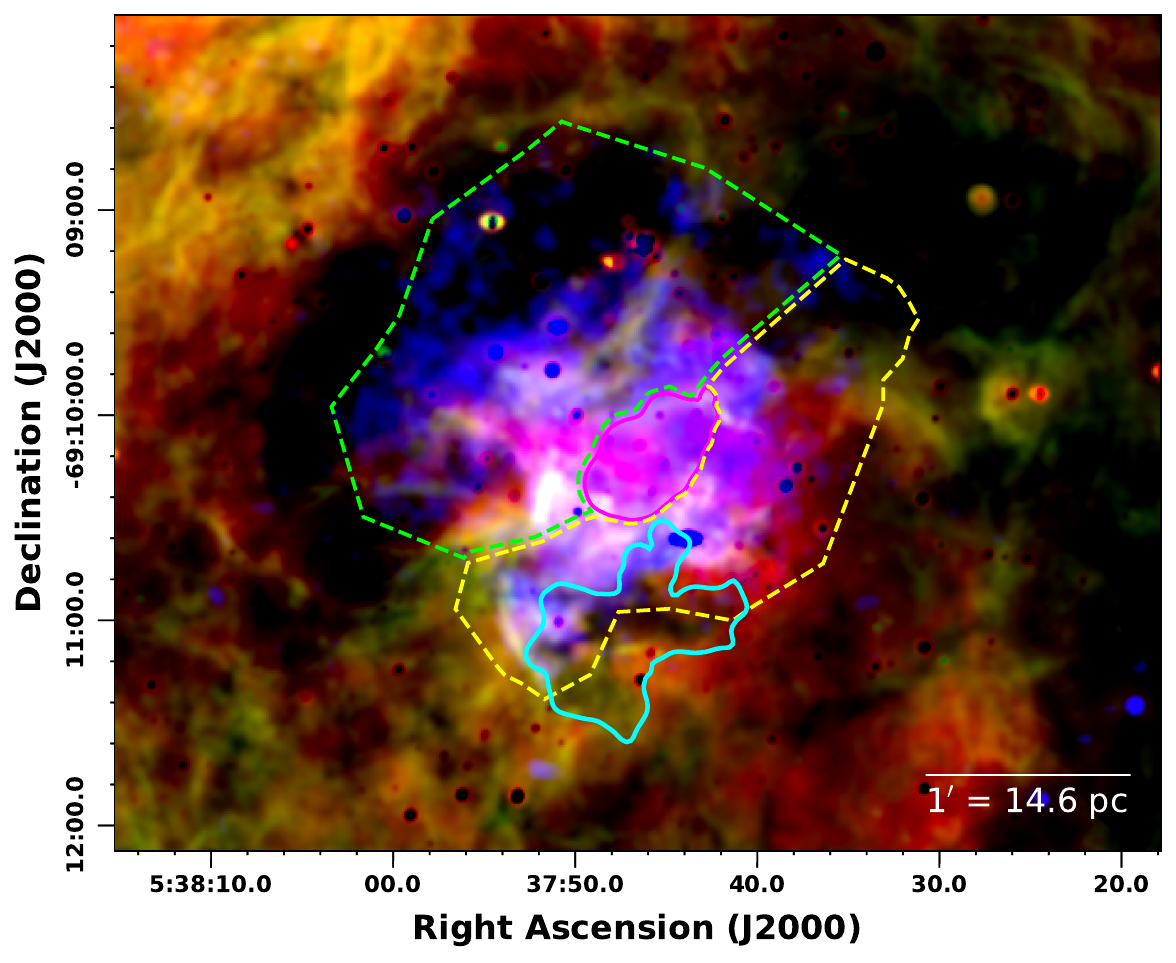}
    \caption{Multiwavelength view of N157B demonstrating the interface between the shock-heated gas and the photoionized surrounding ISM, particularly in the southern part of the SNR. The Chandra broad-band X-rays ($0.5-7.0 \text{ keV}$) are in blue, and the DeMCELS $H\alpha$ and [SII] are in red and green, respectively \citep{DeMCELS2024}. 
    The green and yellow dashed polygons show where we extracted X-ray spectra to measure the ejecta metal content. The solid line, cyan contour toward the south of the SNR traces the Spitzer $8\,\rm \mu m$ mid-infrared emission peak that is also evident in the optical \citep{SageMeixner2006, YChen2006N157BChandraACISSpec}.}
    \label{fig:DeMCELSandChandra}
\end{figure}

\section{Observations and Data Reduction} \label{sec:obs}

The 2 Ms of Chandra data, consisting of 54 observations, were downloaded, reprocessed, and reduced using the Chandra Interactive Analysis of Observations software package (\texttt{CIAO}) v4.14 \citep{FruscioneA2006} and Calibration Database (\texttt{CALDB} v4.10.4).  These observations can be found in the Chandra Data Collection under DOI: \href{https://cxc.cfa.harvard.edu/cda/cdc_dois/cdc_505.html}{10.25574/cdc.505}.  

We use all 54 observations of 30 Doradus and N157B to construct the imaging mosaics shown in Figures~\ref{fig:xraycombined} and \ref{fig:DeMCELSandChandra}. 
Figure~\ref{fig:xraycombined} shows the complete 2~Ms exposure-corrected Chandra X-ray images of 30 Doradus (left) and N157B (right), following the same reduction process as \cite{Rodriguez2026}, with the soft X-rays in red ($0.5-1.2 \text{ keV}$), medium X-rays in green ($1.2-2.0 \text{ keV}$), and the hard X-rays in blue ($2.0-7.0\text{ keV}$). The 54 observations were merged using the \texttt{merge\_obs} \texttt{CIAO} command.

The diffuse soft X-ray emission in 30 Doradus arises from multiple superbubbles and shell-like structures \citep{Chu1990, Townsley2006}. The central region of 30 Dor is dominated by the young ($\sim$2~Myr old) R136 cluster, although several older stellar populations, including Hodge 301, a $15-25\text{ Myr}$ old star cluster, have also contributed to the region's diffuse X-ray emission \citep{Grebel2000, Evans2015, Rodriguez2026}. N157B is among the brightest and hardest X-ray sources in the 30 Doradus field, where its PWN is located $\sim6'$ away from R136 \citep{YChen2006N157BChandraACISSpec, WChen202330DorB, Rodriguez2026}. The image on the right in Figure~\ref{fig:xraycombined} zooms into N157B, where the fast pulsar PSR J0537$-$6910 powers the bright, non-thermal PWN seen in hard X-rays at the SNR center. The strong X-ray thermal emission from the shock-heated ejecta surrounds the PWN out to the SNR's forward shock.

Figure \ref{fig:DeMCELSandChandra} shows the combined Chandra X-ray broad-band image (blue, $0.5-7.0\text{ keV}$) of N157B with $\text{H}\alpha$ (red) and [S\,\textsc{II}] (green) images (continuum and point-source subtracted) from the Dark Energy Camera Magellanic Cloud Emission-line Survey \citep[DeMCELS;][]{DeMCELS2024} overlaid. DeMCELS uses the Dark Energy Camera (DECam) (which has a pixel size of $0.27''$) on the CTIO Blanco 4 m telescope with $\text{H}\alpha$ and [S\,\textsc{II}] narrowband filters, achieving a spatial resolution of $\sim1.1''\text{ to } \sim1.3''$ (depending on seeing), which corresponds to $0.27 - 0.31 \text{ pc}$ at the distance of the LMC. This is $\sim3-5$ times better spatial resolution than the earlier Magellanic Clouds Emission-line Survey \citep[MCELS;][]{SmithMCELS1999} at comparable depth. The [S\,\textsc{II}] and $\text{H}\,\alpha$ optical emission surrounding N157B traces the interface between the SNR and the surrounding photoionized gas of 30 Doradus. 

\begin{figure*}
    \centering
    \includegraphics[width=1\textwidth]{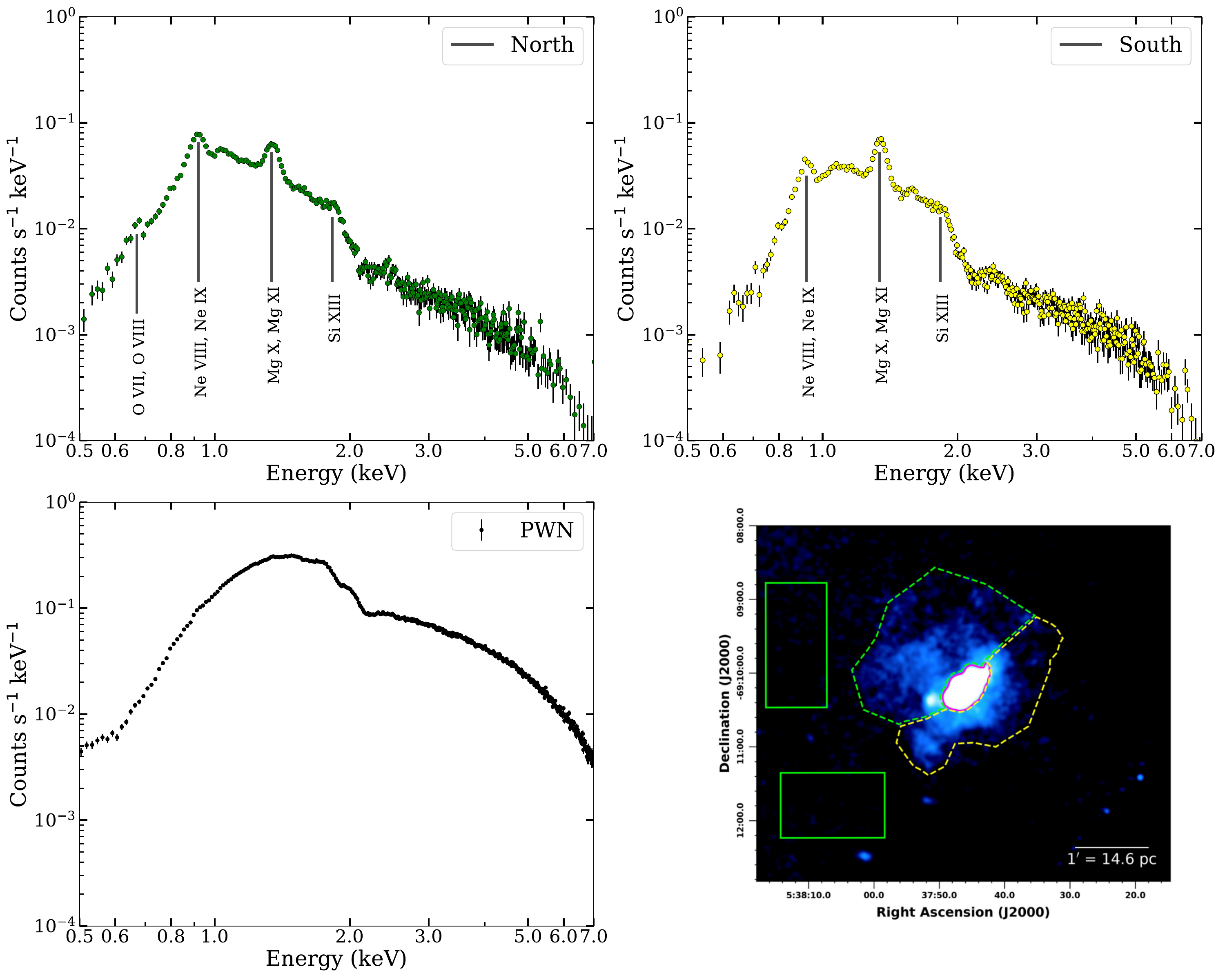}
    \caption{The combined background-subtracted spectra of the north (top left), south (top right), and PWN (bottom left) regions, extracted from all 54 Chandra observations. We label the emission lines observed in the north-south regions. The Chandra X-ray broadband $(0.5- 7 \text{ keV})$ is shown in the bottom-right panel, with the regions overlaid (North: dashed green polygon, South: dashed yellow polygon, PWN: magenta contour, and two background regions: green boxes on the left). Using the LMC distance of $49.6 \text{ kpc}$, $1'$ equals $\approx14.6 \text{ pc}$.}
    \label{fig:combinedregions}
\end{figure*}

\begin{figure}
    \centering
    \includegraphics[width=1\linewidth]{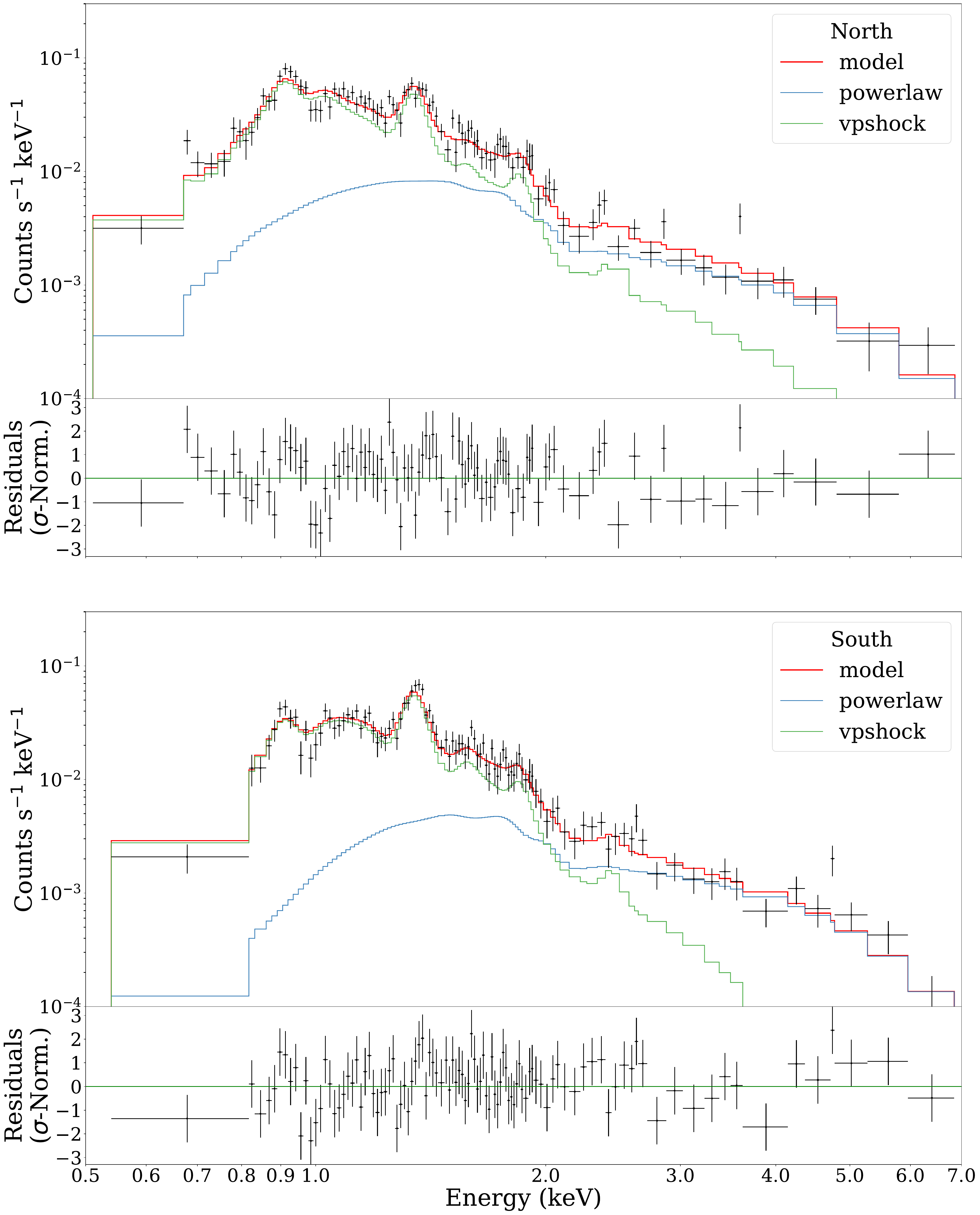}
    \caption{Background-subtracted spectra of the northern and southern regions from the deepest (94 ks) observation (ObsID 16192) with the total spectral model fit in red, with the separate model components and residuals plotted. We fit the thermal component with the XSPEC vpshock model (in green) and the non-thermal component with an added power-law (in blue). The thermal (non-thermal) emission dominates below $< 2 \text{ keV} (> 2 \text{ keV})$.}
    \label{fig:obs3_north_south_specfit}
\end{figure}

\section{Spectral Analysis} \label{sec:spectralanalysis}

All 54 Chandra observations from the two polygon regions north and south of the PWN are shown in the lower right panel in Figure \ref{fig:combinedregions}. For each observation, we extract background spectra, using the \texttt{CIAO} command \texttt{specextract}, from two nearby source-free regions located on the same ACIS CCD as the corresponding source region. The two background regions are $\sim0.8 ' \text{ and} \sim1.2'$ away from the remnant and have a total area of $9441$ $\text{arcsec}^{2}$. We select these nearby background regions to minimize variations in the diffuse 30 Doradus background. 

We combine the spectra using the \texttt{CIAO} command \texttt{combine\_spectra} to identify spectral features qualitatively shown in Figure~\ref{fig:combinedregions}. However, we opt to fit the spectral data jointly (rather than fitting the combined spectra) because the variations in the auxiliary response files (arf) can introduce misleading/systematic uncertainties\footnote{See https://cxc.cfa.harvard.edu/ciao/threads/combine/}. 

Additionally, in the joint spectral fitting, we only model spectra from the 35 longest observations ($>$30~ks each), yielding a total exposure of $\sim1.67\text{ Ms}$, because we find that including the shorter observations that have limited photon statistics increases the uncertainties on the spectral parameters. In the 35 longest observations, the northern region (green-dashed polygon, total area = $9946$ $\text{arcsec}^{2}$) has $>14,000$ net counts in the full $0.5-7$~keV band, and the southern region (yellow-dashed line, total area = $6274$ $\text{arcsec}^{2}$) has $>10,000$ net counts in the full band across the 35 observations. 

The background-subtracted spectra from the two regions are fit and analyzed using PyXSPEC (v2.1.4) \citep{Gordon2021}, the Python application of the X-ray spectral fitting software XSPEC (v12.14.1) \citep{Arnaud1996}. We fit the spectra from the 35 observations simultaneously in PyXSPEC, retaining the individual response files for each observation. For both regions, we employ an XSPEC model that includes a multiplicative constant component (\texttt{const}), two absorption components (\texttt{phabs} and \texttt{vphabs}), a shocked plasma component (\texttt{vpshock}), and a power-law component (\texttt{powerlaw}). We include a multiplicative \texttt{const} component and allow it to vary for each observation to account for relative normalization differences arising from calibration uncertainties and observation-dependent variations. We model absorption with a fixed Galactic foreground (\texttt{phabs}) component and a second (\texttt{vphabs}) component representing absorption local to N157B. We fix the Galactic column density to $N_{\rm H}^{\rm MW}=6.44\times10^{20} \text{cm}^{-2}$ \citep{DickeyLockman1990}, consistent with the previous X-ray measurements toward N157B. For the absorption component intrinsic to N157B and the LMC, we initialize the column density at $N_{\rm H}^{\rm LMC}=0.50\times10^{22} \text{cm}^{-2}$ derived from the HI4PI survey \citep{HI4PI2016} and allow it to vary during fitting. For the \texttt{vphabs} component, we fix He to its solar value while all metals are fixed at $0.5$ times the solar abundances of \citet{Asplund2009}, consistent with the mean LMC ISM metallicity \citep{Maggi2016}. We model the SNR's thermal emission using \texttt{vpshock}, a plane-parallel non-equilibrium ionization shock model appropriate for recently shock-heated plasma with a range of ionization timescales.
We initialize the temperature to $kT$ = 0.5~keV in both the north and south regions and allow it to vary. In the northern region, we allow O, Ne, Mg, and Si abundances to vary.
In the southern region, the O abundance is poorly constrained because the larger absorbing column strongly attenuates the soft X-ray band where the O lines would be detected. We therefore only fix the O abundance in the \texttt{vpshock} component to $0.5$ times solar for this region.
For both regions, the normalization and ionization timescale ($n_{\rm e}t$) vary. We add a power-law to account for the non-thermal contribution from the PWN to the spectra. When allowing the photon index to vary, the results led to unphysical/unconstrained values, so we fix the photon index to $\Gamma = 2.3$, consistent with \citet{YChen2006N157BChandraACISSpec}'s best spectral fit of the entire SNR and \cite{Townsley2024X-rayTREX30DorN157B}'s power-law results.

\section{Results} \label{sec:results}

\subsection{Spectral Fitting and Abundances} \label{sec:fitsandabund}
 
In Figure \ref{fig:combinedregions}, we present the combined extracted spectra of all 54 observations from the two ejecta regions and the PWN to demonstrate the apparent spectral features qualitatively. 
The north and south spectra (top panels) show prominent emission lines below $\sim2 \text{ keV}$, demonstrating a strong thermal-plasma contribution. The enhanced metal abundances obtained from the spectral fits indicate that the selected regions are likely dominated by shock-heated SNR ejecta. 
The combined PWN spectrum (bottom left) is smooth and featureless, consistent with synchrotron emission.   

Figure \ref{fig:obs3_north_south_specfit} shows the spectral fits for the north and south regions from the deepest single observation, ObsID 16192 $(94\text{ ks})$, given here as an example of the 35 observations we fit jointly. As expected from Figure \ref{fig:combinedregions}, the thermal component (the green lines) dominates the spectra below $\sim 2 \text{ keV}$ in both regions, while the power-law component (blue line) dominates above $\sim 2 \text{ keV}$.
Table \ref{tab:spec_reg_results} lists the best-fit parameters for both ejecta-dominated regions.

\begin{table*}
\centering
    \caption{The spectral fit results of each region's column densities $(N_H^{\text{LMC}
    })$, plasma temperatures $(kT)$, abundances $(X/X_{\odot})$, ejecta's ionization timescale $(n_e t)$, normalization parameter of the plasma, and the fit's reduced $\chi^2$.}
    
    \setlength{\tabcolsep}{12pt}
    \begin{tabular}{l c c }
        \hline
         Parameter & North & South \\
        \hline
         $N_H^{LMC} (\times10^{22}\text{cm}^{-2})$ & $0.83_{-0.13}^{+0.08}$ & $2.31_{-0.09}^{+0.15} $  \\
         $kT$(keV)  &  $1.37_{-0.09}^{+0.22}$ & $0.68_{-0.05}^{+0.04}$    \\
         $\text{O}/\text{O}_\odot$ & $0.71_{-0.18}^{+0.17}$ & $0.5$  \\
         $\text{Ne}/\text{Ne}_\odot$& $1.75_{-0.19}^{+0.26}$  & $1.54_{-0.13}^{+0.14} $  \\
         $\text{Mg}/\text{Mg}_\odot$ & $1.16_{-0.09}^{+0.17}$ & $0.96_{-0.04}^{+0.07} $  \\
         $\text{Si}/\text{Si}_\odot$ & $0.52_{-0.06}^{+0.10}$ & $0.33_{-0.04}^{+0.04}$ \\ 
         $n_{e}t$ ($\times10^{10}\text{s}/\text{cm}^{3}$) & $4.45_{-0.59}^{+0.47}$ & $6.75_{-0.93}^{+1.47} $    \\
         $\rm{norm } (\times 10^{-4})$ & $3.54$ & $9.43$ \\
         $\chi^2/\text{dof}$& $5085/4910=1.03$ & $ 4533/4269=1.06$\\ 
        
        \hline
    \end{tabular}
    \label{tab:spec_reg_results}
\end{table*}

To test for the presence of CX emission as proposed by \cite{Townsley2024X-rayTREX30DorN157B}, we added an astrophysical charge exchange component \citep[VACX:][]{SmithACX2012} to the spectral model described above, and used an F-test to assess whether it improves the fit. We adopt $p < 0.003$ as the threshold indicating statistically significant improvement and treat results only as indicative. In the northern region, the F-test yields a $p = 4.32\times10^{-5}$, suggesting the presence of CX emission there. 
In the southern region, the F-test yields $p = 0.0056$; thus we find no improvement in the spectral fit with the CX component there. 

\begin{figure}[t]
    \centering
    \includegraphics[width=\linewidth]{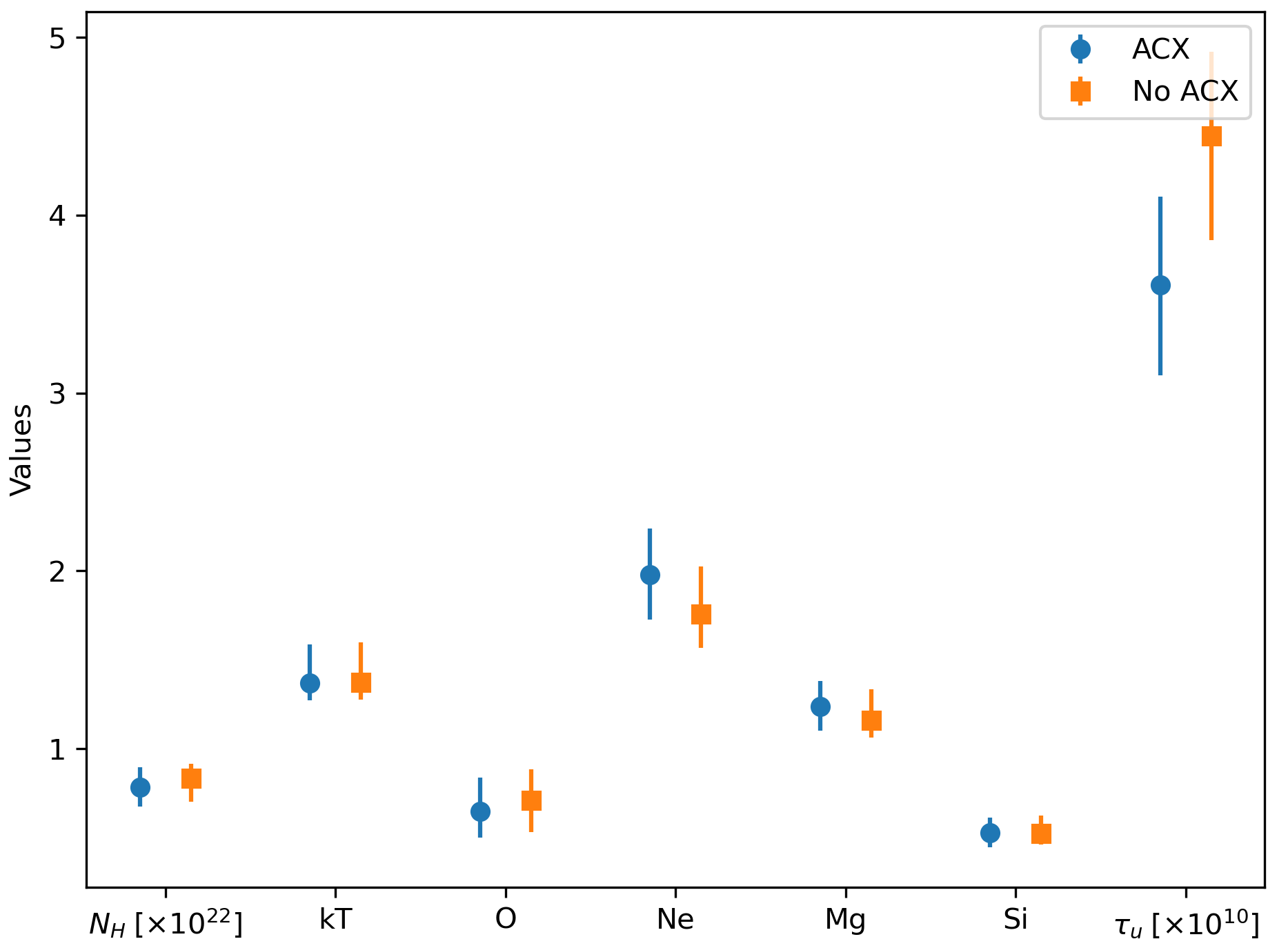}\\[4pt]
    \includegraphics[width=\linewidth]{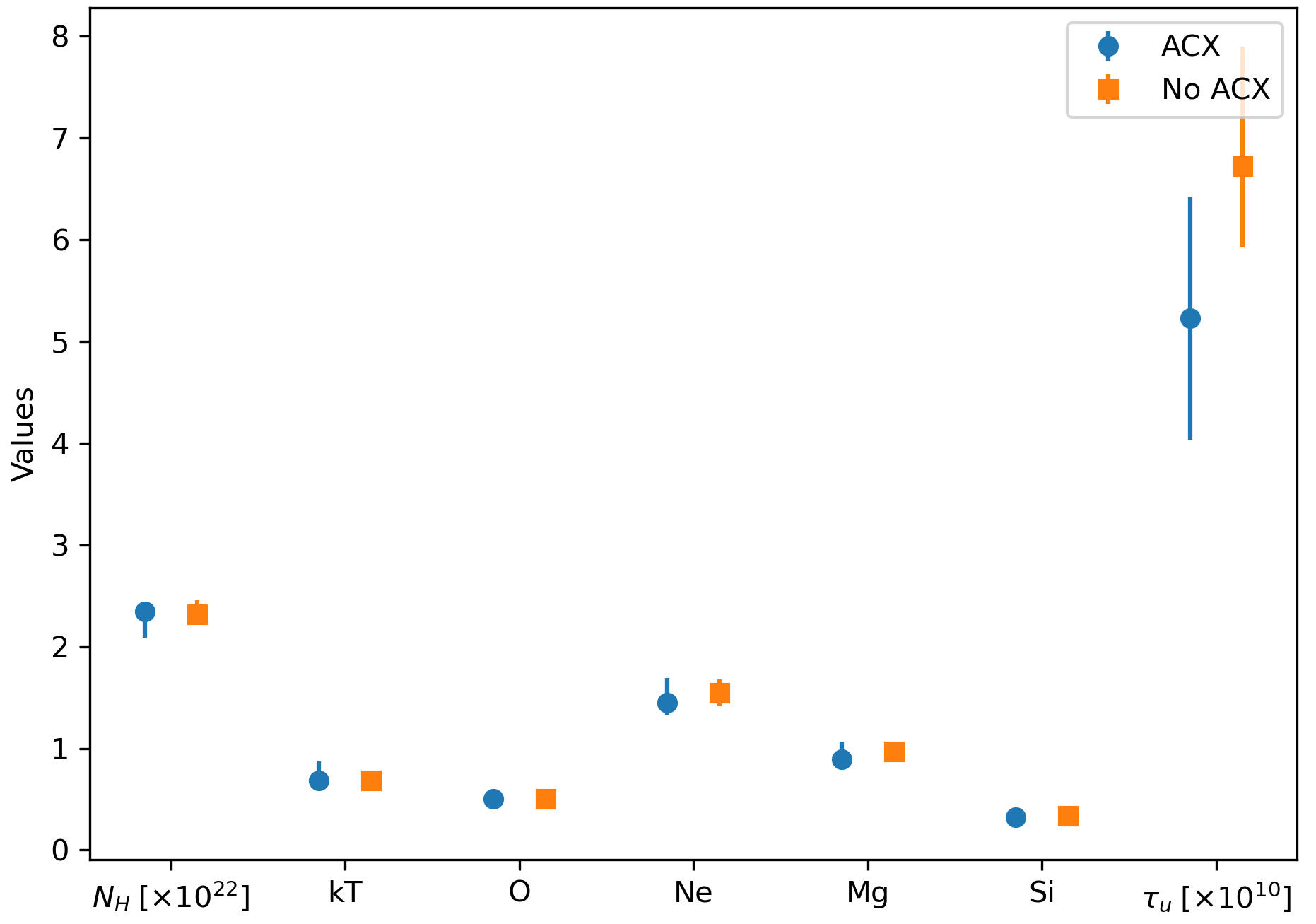}
    \caption{The best-fit values from fitting the northern (top panel) and southern (bottom panel) spectra with (without) the XSPEC charge exchange model (ACX) are shown with blue (orange) points.}    
    \label{fig:vacx_regions}
\end{figure}

We note that the CX component contributes $7\%$ of the broad-band X-ray emission in the northern region, and the thermal plasma abundances are statistically the same in the fits with and without a CX component (see Figure~\ref{fig:vacx_regions}). 
However, inclusion of the CX component yields lower best-fit ionization timescales (albeit still within the confidence intervals). We discuss the possible presence of CX emission and its impact on the spectral parameters in Section~\ref{sec:disc_remnant_props}. 

In the northern region, the elements we observe in the soft X-rays are O, Ne, Mg, and Si. We specifically find that O, Ne, and Mg have higher abundances than the LMC's hot ISM metallicity $(0.5 Z_{\odot})$, indicating the emission arises from metal-rich ejecta. The temperature $kT$ in this region is slightly hotter than in the southern region, and the column density $N_{\rm{H}}^{\rm{LMC}}$ is slightly lower than in the southern region. As noted above, the higher column density in the southern region precludes constraints on O, and we only measure Ne, Mg, and Si there. We find that both the north and south regions have ionization timescales $n_{\rm{e}} t < 10^{11} \text{ s}\text{ cm}^{-3}$, indicating the shock-heated ejecta has not yet reached CIE (which typically requires $n_{\rm{e}} t > 10^{12} \text{ s}\text{ cm}^{-3}$; \citealt{Smith2010}).

To estimate the progenitor mass of N157B, we compare the observed abundances to those predicted by CCSN models. For our analysis, we compare them to \cite{Sukhbold2016ApJ} yields, which we describe in Section \ref{sec:ccsnemodels}. Because these models predict the mass of each element synthesized in the explosion rather than a number abundance relative to hydrogen, we must first convert our XSPEC-derived abundances into ejecta masses. For the conversion, we follow the method of \cite{HollandAshford2023} and describe the analysis steps here.

For an element $X$, XSPEC outputs the best-fit abundance relative to the solar value,

\begin{equation}
\mathrm{abund} (\rm{X}/\rm{H}) = \frac{(n_{\rm{X}}/n_{\rm{H}})}{(n_{\rm {X}}/n_{\rm{H}})_{\odot}} \equiv Z_{\rm{ab}_{\rm{X}}},
\end{equation}

\noindent where $n_{\rm X}$ and $n_{\rm H}$ are the number densities of element $X$ and hydrogen, respectively. To convert this abundance ratio into mass, we need the hydrogen number density, $n_{\rm H}$. We can derive $n_{\rm H}$ from the norm of the vpshock component which represents the angular-diameter-distance-scaled emission measure of the plasma, defined as

\begin{equation}
\mathrm{norm} = \frac{10^{-14}}{4\pi D^2} \int n_{\rm{e}} n_{\rm{H}}  dV \approx \frac{10^{-14}}{4\pi D^2} n_{\rm{e}} n_{\rm{H}} V_{\rm{emit}}.
\end{equation}

\noindent In the expression, $D$ is the distance to the LMC, $V_{\rm emit} = V_{\rm tot} \ f$ is the emitting volume, expressed as the total region volume $V_{\rm{tot}}$ (the projected area of the extraction region times a path length equal to twice the remnant's radius) times a filling factor $f$. We adopt the electron density and hydrogen density relation, $n_{\rm{e}} \equiv C_{\rm e} \ n_{\rm{H}} \approx 1.2\ n_{\rm{H}}$ \citep{Sarazin1986}, which is appropriate for a fully ionized plasma with approximately hydrogen and helium composition. 
$C_{\rm e}$ is the multiplicative factor that sums over the electron contributions from ionized elements \citep{HollandAshford2023} and equals 1.2 for a hydrogen-dominated plasma. Although the assumption may not strictly hold for metal-rich ejecta, its effect largely cancels in elemental mass ratios derived within a given extraction region. Substituting this relation and solving for $n_{\rm{H}}$ gives 

\begin{equation}
n_{\rm H} = \frac{(\mathrm{norm} \ 4\pi \ D^2 \ 10^{14})^{1/2}}{(1.2 \ V_{\mathrm{emit}})^{1/2}}.
\end{equation}

The mass of the element $X$ within the emitting volume is then 

\begin{equation}
M_{\rm X} = m_{\rm X} \  n_{\rm H} \ A_{\mathrm{sol_{X}}} \ Z_{\mathrm{ab_{X}}} \ V_{\mathrm{emit}},
\end{equation}

\noindent where $A_{\rm{sol}_X}$ is the solar abundance of the element $X$ with respect to hydrogen and $m_{\rm X}$ is the atomic mass of element $X$. Substituting $n_{\rm H}$ into the expression above results in  

\begin{equation}
M_{\rm X} = 1.2^{-1/2} \ m_{\rm X} \ A_{\mathrm{sol_X}} \ Z_{\mathrm{ab_X}} \ (\mathrm{norm} \ 4\pi \ D^2  \ 10^{14}  \ V_{\mathrm{emit}})^{1/2}.
\end{equation}

For a given region, we assume the filling factor $f$ and distance $D$ are the same for the northern and southern regions. These terms therefore cancel when we take the ratio of two element masses, and our reported mass ratios are independent of the distance to N157B and the filling factor, the two largest sources of systematic uncertainty in $M_{\rm X}$.  

\begin{table}[t]
  \centering
  \caption{Ejecta mass and mass ratios. Uncertainties are at $90\%$ confidence. Global uncertainties combine the northern and southern regions in quadrature.}
  \label{tab:abund_mass}
  \setlength{\tabcolsep}{10pt}
  \begin{tabular}{l c c}
    \multicolumn{3}{c}{Ejecta mass ($M_{\odot}$)} \\
    \toprule
    Elements & North & South \\
    \midrule
    $\mathrm{O}$  & $0.327^{+0.080}_{-0.083}$ & $0.366$\tablenotemark{a} \\
    $\mathrm{Ne}$ & $0.176_{-0.018}^{+0.027}$ &  $ 0.247_{-0.017}^{+0.022}$ \\
    $\mathrm{Mg}$ & $0.065_{-0.005}^{+0.009}$ &  $0.086_{-0.003}^{+0.007}$ \\
    $\mathrm{Si}$ & $0.027_{-0.003}^{+0.005}$ &  $0.028_{-0.003}^{+0.004}$  \\
    \bottomrule
  \end{tabular}
  \bigskip
  \setlength{\tabcolsep}{7pt}
  \begin{tabular}{l c c c}
    \multicolumn{4}{c}{Mass ratios} \\
    \toprule
    Mass ratios & North & South & Global \\
    \midrule
    O/Si\tablenotemark{b}  & $11.76_{-3.83}^{+3.15}$ & $13.05_{-1.81}^{+1.28}$ & $11.76_{-3.83}^{+3.15}$ \\
    Ne/Si & $6.35_{-1.46}^{+1.21}$  & $8.80_{-1.37}^{+1.18}$ & $ 7.58^{+0.85}_{-1.04}$ \\
    Mg/Si & $2.36_{-0.52}^{+0.44}$  & $3.09_{-0.44}^{+0.39}$ & $2.73^{+0.30}_{-0.35}$ \\
    \bottomrule
  \end{tabular}
  \tablenotetext{a}{Abundance was frozen to LMC ISM value.}
  \tablenotetext{b}{Oxygen ejecta mass found in the northern region is adopted as the global $(\mathrm{O}/\mathrm{Si})$ mass ratio due to the high column density in the south.}
\end{table}

We calculate the mass ratios relative to Si -- O/Si, Ne/Si, and Mg/Si -- separately for the north ($N$) and south ($S$) regions. We then sum the elemental masses before taking the ratio to obtain a ``global'' mass ratio, which is the combined mass ratio of each region, ${R}_{\rm{best}} = ({X}_{\rm{N}} + {X}_{\rm{S}}) / (\rm{Si}_{\rm{N}} + \rm{Si}_{\rm{S}})$. In Table \ref{tab:abund_mass}, we present the ejecta masses and the mass ratios relative to $\rm Si$ for both the northern and southern regions. The ``global'' ratios combine the inferred masses from the northern and southern regions and therefore depend on their relative emitting volumes and filling factors $f$. We assume that the two regions have the same filling factor; under this assumption, the global ratios are independent of the absolute filling factor and distance $D$. For O/Si, we adopt the north ratio as the ``global" mass ratio since O was not constrained in the South due to high column density there. We estimate approximate 90\% confidence ranges on the mass ratios by propagating the one-parameter XSPEC confidence intervals, using the XSPEC {\texttt error} command, on the fitted abundances. When combining the northern and southern regions into global ratios, we add their mass uncertainties in quadrature, since the two regions are fit independently.

\subsection{Comparisons to Nucleosynthetic Yields in CCSN Models} \label{sec:ccsnemodels}

\begin{figure*}
    \centering
    \includegraphics[width=\textwidth]{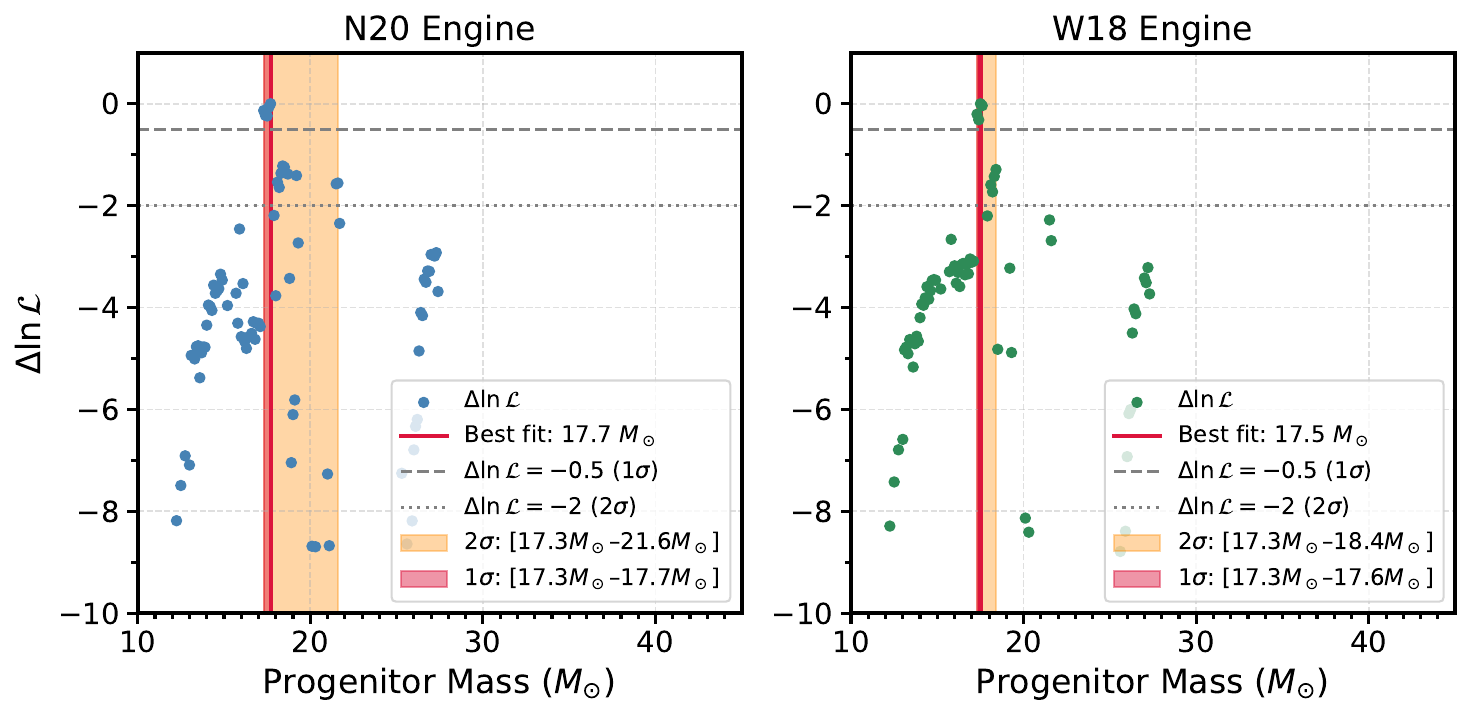}
    \caption{$\Delta ln L$ as a function of progenitor mass for the N20 and the W18 explosion models from \cite{Sukhbold2016ApJ}, using the element-summed yields and including a 20\% systematic uncertainty. The red vertical line marks the best-fit progenitor grid mass. The dashed \& dotted horizontal lines (shaded regions) indicate the $1\sigma$ and $2\sigma$ best-fit likelihood confidence thresholds (mass ranges). }
    \label{fig:ccsne_nucleo_fits}
\end{figure*}

\begin{figure}
    \centering
    \includegraphics[width=1\linewidth]{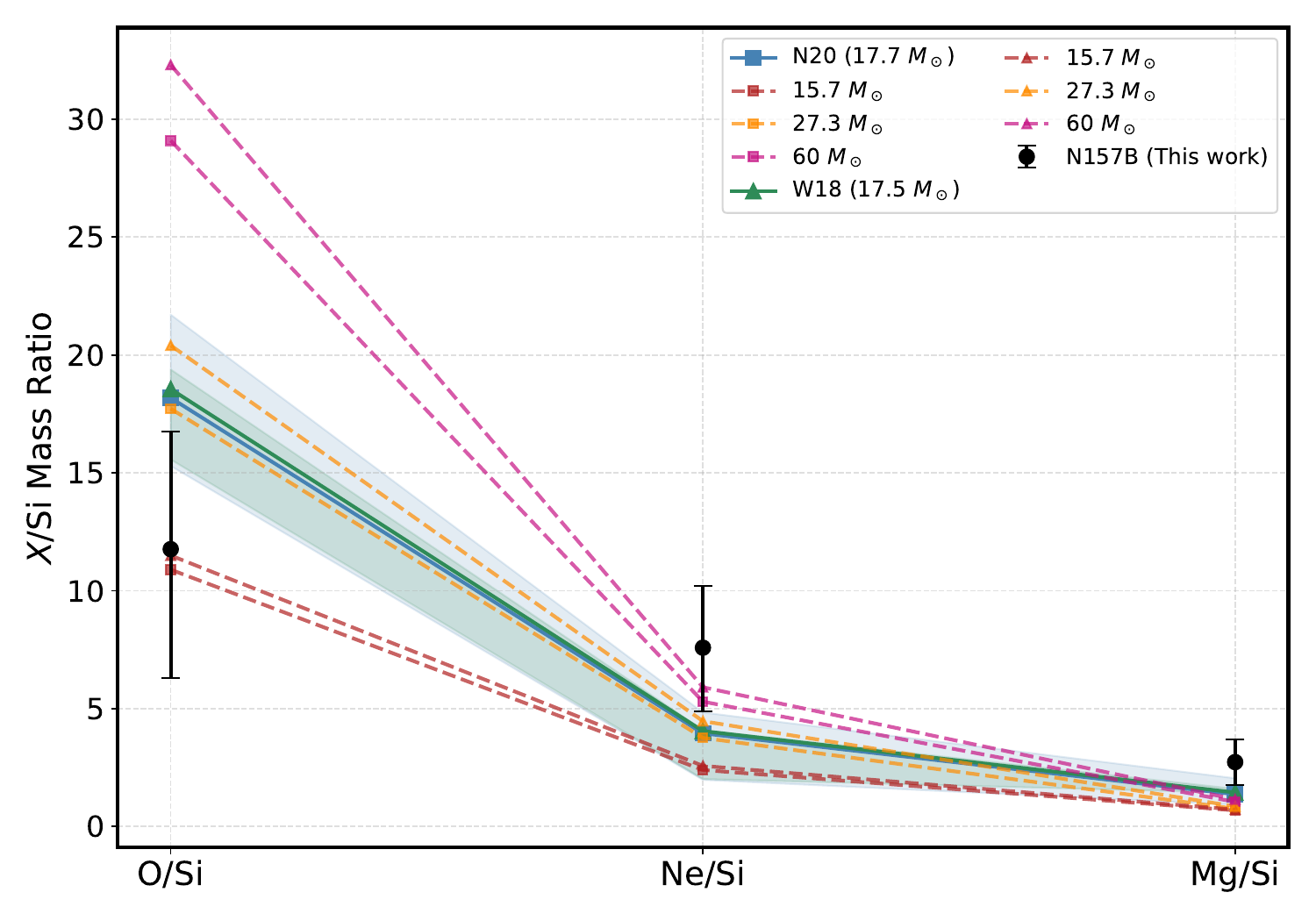}
    \caption{The observed total ejecta mass ratios O/Si, Ne/Si, and Mg/Si for N157B (black points with asymmetric error bars propagated from XSPEC best-fit errors at 90\% confidence, including the 20\% systematic uncertainty added in quadrature) compared to the element-summed \cite{Sukhbold2016ApJ} model yield predictions at the best-fit progenitor mass for each engine (N20: $17.7\,M_{\odot}$; W18: $17.5\,M_{\odot}$). The shaded bands show the range of model metal ratios for all grid masses within the $2\sigma$ likelihood threshold of each engine. 
    Mass ratio yields of different progenitor masses ($15.7\,M_{\odot}$, $27.3\,M_{\odot}$, and $60\,M_{\odot}$ ) from \cite{Sukhbold2016ApJ} are also plotted for comparison.}
    \label{fig:abundances_plot}
\end{figure}

We compare the observed ``global'' (combined) ejecta mass ratios from the northern and southern extraction regions in Table~\ref{tab:abund_mass} (O/Si, Ne/Si, Mg/Si) to those predicted by the CCSN nucleosynthetic yields of \cite{Sukhbold2016ApJ}. 
Because the X-ray abundances measure the total mass of each element, we sum the yields of all stable isotopes of each element yielded by the models ($^{16}$O + $^{17}$O + $^{18}$O) when computing the model mass ratios. Summing over isotopes instead of using the prominent isotope produced changes the model ratios of O/Si, Ne/Si, and Mg/Si by $-7\%$, $-3\%$, and $+23\%$, respectively, near the best-fit mass but does not change the best-fit progenitor masses.

The models consist of three neutrino-driven engines calibrated to observed supernovae: The N20 model is calibrated to SN 1987A using a $20 M_\odot$ blue supergiant progenitor, which covers a range of $12.5M_\odot-120M_\odot$ progenitor masses. W18 is also calibrated to SN 1987A using a rotating $18 M_\odot$ blue supergiant progenitor and covers progenitor masses of $12.5M_\odot-120M_\odot$. The Z9.6 model is calibrated to the Crab Nebula and covers the lower end of progenitor masses for stars, $9M_\odot-12M_\odot$. We only use yields from massive stars that successfully explode in the \cite{Sukhbold2016ApJ} models; there are some masses within the $15M_{\odot}$ to $120 M_{\odot}$ range that instead undergo collapse to a black hole without explosion (see their Figure 13) that we do not include in our analysis.  

To find the best-fit progenitor mass from the models, we construct a log-likelihood grid over the discrete set of progenitor masses provided in that engine's model. At each available mass $M$, we compare our observed global mass ratios (summed over the north and south regions) to the model-predicted ratios for O/Si, Ne/Si, and Mg/Si. For each ratio $i$, we compute the residual $\Delta_i(M) = R_i^{\rm{ obs}} - R_i^{\rm{model}}(M)$ (where $R_i^{\rm obs}$ is the observed mass ratio calculated in the earlier expression $\rm{R}_{\rm{best}}$) and evaluate a simple Gaussian log-likelihood 

\begin{equation}
    \ln \mathcal{L}_i(M) = -\frac{1}{2} \bigg(\frac{\Delta_i(M)}{\sigma_i}\bigg)^2,
\end{equation}

\noindent where $\sigma_{i}$ is the lower observed uncertainty if $\Delta_i(\rm M) > 0$ (the model lies below the observed ratio) or the upper observed uncertainty if $\Delta_i(\rm M) < 0$, 
reflecting the asymmetric errors on our measured ratios (Table~\ref{tab:abund_mass}). 

Because the XSPEC uncertainties are 90\% confidence intervals, we divide them by 1.645 to convert them to approximate $1\sigma$ errors (assuming Gaussian uncertainties) before computing the likelihood. We also add a 20\% systematic uncertainty in quadrature to each mass ratio to account for unknown filling factors, following the same convention as \cite{Holland-Ashford2025}. 

We sum $\ln \mathcal{L}_i$ over the three mass ratios to obtain a total log-likelihood at each grid mass, $\ln\mathcal{L}(M) = \sum_i \ln\mathcal{L}_i(M)$, and normalize relative to the peak, $\Delta \ln\mathcal{L}(M) = \ln\mathcal{L}(M) - \max[\ln\mathcal{L}(M)]$. We treat the three mass ratios as independent when constructing the likelihood. Because all ratios share Si in the denominator and arise from correlated spectral parameters, this approximation may underestimate the uncertainty on the progenitor mass constraint. 

The best-fit progenitor mass is the grid mass that maximizes $\ln\mathcal{L}$, which can also be expressed as the mass that minimizes $\Delta \chi^2 \equiv -2\Delta\ln\mathcal{L}$. We define approximate $1\sigma$ and $2\sigma$ likelihood regions using the single-parameter thresholds $\Delta\chi^2\leq1$ and $\Delta\chi^2\leq4$, respectively. Because the yield grid is discrete and non-uniform, and because theoretical model uncertainties are not included, these intervals should be interpreted as likelihood-based constraints. 
The likelihood calculation includes the observational uncertainties and the 20\% filling-factor systematic on the measured abundance ratios, but not the theoretical uncertainties in the CCSN yield predictions. 
Consequently, the inferred progenitor mass ranges should be interpreted as conditional on the adopted \citet{Sukhbold2016ApJ} explosion models. We report the intervals as the minimum and maximum grid masses for these thresholds.

Figure \ref{fig:ccsne_nucleo_fits} shows the log-likelihood ($\Delta ln L$) as a function of progenitor mass for the N20 and W18 explosion models from \cite{Sukhbold2016ApJ}. We find that the N20 and W18 models give similar results: for N20 we find a best-fit grid mass of $17.7\,M_{\odot}$ ($2\sigma$ range $17.3-21.6\,M_{\odot}$); for W18 we find $17.5\,M_{\odot}$ ($2\sigma$ range $17.3-18.4\,M_{\odot}$). 
The combined fit is statistically poor because no single model reproduces all three ratios: at the best-fit masses the observed O/Si lies below the model predictions while Ne/Si and Mg/Si lie above them, and models that match the observed O/Si underpredict Ne/Si and Mg/Si. Since the likelihood does not include theoretical uncertainties in the yields, this tension may partly reflect uncertainties or limitations in the model yields. 

Figure~\ref{fig:abundances_plot} shows the observed ratios overlaid with the respective model predictions from \citet{Sukhbold2016ApJ} at the best-fit mass. 
At the best-fit masses, O/Si lies well below the best-fit model predictions, while Ne/Si and Mg/Si are closer to their respective best-fit model yields.
For oxygen, this discrepancy may arise because the observed value only comes from the northern region, as the high column density in the south precluded constraints on the O ejecta abundance there.

The Z9.6 prescription yields a best-fit mass of $11.8\ M_{\odot}$, at the upper boundary of its available progenitor mass grid. This indicates that the Z9.6 lower mass model grid does not provide a well-constrained fit to the measured abundance ratios. Because the Z9.6 prescription is intended primarily for low-mass progenitors and is not calculated over the mass range favored by the N20 and W18 engines, we do not include it in Figure \ref{fig:ccsne_nucleo_fits}.

\section{Discussion} \label{sec:discussion}

\subsection{N157B Remnant Properties} \label{sec:disc_remnant_props}

After fitting the northern and southern regions of N157B, we find that the best-fit parameters differ: the best-fit models indicate the northern region has a higher plasma temperature, lower ionization timescale, and lower intrinsic column density than the southern region. Soft X-ray emission in the southern region is attenuated by the higher column density there, preventing a meaningful constraint on the O abundance (see Section~\ref{sec:disc_progmass}). The north-south difference we measure is not due to a single effect but a combination of column density, plasma temperature, and ionization state as a result of the SN and the surrounding environment.

A gradient in absorbing material across the SNR within the complex gas distribution of 30 Doradus could produce the column difference with no intrinsic asymmetry in the ejecta. If this scenario is true, then the abundance ratios should agree between the two regions. Another possible scenario to consider was proposed by \cite{YChen2006N157BChandraACISSpec}, where the explosion occurred near a dense cloud, generating a reflected shock that enhances the thermal emission. The cloud is the strongest diffuse mid-infrared emission peak south of the pulsar and is also seen in the optical (see Figure~\ref{fig:DeMCELSandChandra}). This suggests stronger shock processing and mixing in the south, where the SN ejecta would encounter denser material and be re-shocked. 

The southern abundances are also slightly lower than the northern ones, but we still observe abundances (Ne and Mg) well above the LMC ISM value, so we cannot attribute the lower southern abundances to mixing with ambient material. 
The fitted Si abundance in the southern region is below the adopted $0.5$ solar LMC ISM baseline. Because a sub-LMC abundance is not straightforward to reconcile with an ejecta-dominated interpretation, this result may reflect systematic uncertainties in e.g. the single component plasma model or the background subtraction. However, the Mg/Si and Ne/Si mass ratios are consistent between the two regions within their uncertainties.

The temperatures in both regions also differ substantially (the north is $2$ times hotter than the south). The ionization timescales are $n_{\rm e} t < 10^{11} \rm s \text{ cm}^{-3}$ in both regions, confirming that neither has reached CIE, but the southern value is slightly higher than the northern one. The difference in temperature and ionization timescales could favor the dense cloud scenario presented by \cite{YChen2006N157BChandraACISSpec}. However, these differences are not unique signatures of cloud interaction and could also result from asymmetric reverse-shock propagation, projection effects, or parameter degeneracies in the spectral modeling. Thus, these scenarios are likely not mutually exclusive, and in order to further explore their possibilities, the optical kinematic data and mid-infrared tracers of dust and dense gas need to be considered in the future.

The PWN spectrum shown in Figure \ref{fig:combinedregions} is smooth, hard, and essentially featureless, as expected for synchrotron emission from a PWN, as previously studied by \cite{YChen2006N157BChandraACISSpec} and \cite{Townsley2024X-rayTREX30DorN157B}. We do not fit the PWN spectra separately, as it is outside the scope of this analysis. As noted in Section~\ref{sec:spectralanalysis}, we model the non-thermal emission in the north and south regions using a power-law component with a photon index of $\Gamma=2.3$, following the global photon index found by \cite{YChen2006N157BChandraACISSpec}. 

Our spectral results can be compared directly with those of \citet{YChen2006N157BChandraACISSpec}. Two main differences between our work and \cite{YChen2006N157BChandraACISSpec} are that our effective exposure is $\sim1.67 \text{ Ms}$ across 35 observations, which is significantly longer than the $\sim48 \text{ ks}$ analyzed by \cite{YChen2006N157BChandraACISSpec}, yielding  $>$10,000 net counts in our large regions. Additionally, they divided the SNR into three ejecta-dominated regions and eight regions associated with the PWN. They fit a single-ionization timescale NEI component, whereas we use a vpshock component, a plane-parallel shock model that integrates over a range of ionization timescales and provides a physically-motivated description of recently shocked plasma in a SNR. They fixed the metal abundance to $0.3 \text{ Z}_{\odot}$, while we adopt $0.5\text{ Z}_{\odot}$ following the hot ISM results of \cite{Maggi2016}. Despite these differences, our metal ratios are consistent with those of \cite{YChen2006N157BChandraACISSpec}. Their wide range of best-fit temperatures, $kT \approx 0.23-1.47\text{ keV}$ across their small regions shows variations of thermal conditions in the SNR, generally consistent with our result that the north and south have a factor of two difference in our temperature ($kT = 1.37^{+0.22}_{-0.09}$~keV and $kT = 0.68^{+0.04}_{-0.05}$~keV, respectively).

Their abundance measurements are broadly consistent with ours within the statistical and systematic uncertainties, although the detailed values differ because of the different extraction regions, spectral models, assumed LMC ISM abundances, and exposure times. 
In their southern region (their region D1), they measured $\rm (Ne/H) = 1.38^{+0.36}_{-0.30} \, (Ne/Ne_{\odot} = 1.99^{+0.52}_{-0.43})$ and $\rm (Mg/H) = 2.23^{+1.10}_{-0.84} \, (Mg/Mg_{\odot}= 2.13^{+1.05}_{-0.80})$, which are comparable to our southern $\rm (Ne/Ne_{\odot})$ and $\rm (Mg/Mg_{\odot})$ values. In their northern regions (D2 and D3), they found disparate results from ours. Specifically, in D2, they measured  $\rm (Ne/H)= 0.96\pm0.26 \, (Ne/Ne_{\odot} = 1.38\pm0.37)$ and $\rm (Mg/H) = 0.50^{+0.31}_{-0.15} \, (Mg/Mg_{\odot} = 0.47^{+0.29}_{-0.14})$; thus only our Ne results agree with their measured values. In their D3 region, they found $\rm (O/H) = 0.79^{+1.29}_{-0.40} \,\, (O/O_{\odot} = 1.37^{+2.38}_{-0.69})$ and $\rm (Ne/H) = 0.51^{+0.50}_{-0.20} \,\, (Ne/Ne_{\odot} = 0.73^{+0.72}_{-0.28})$. We find similar $\rm (O/O_{\odot})$ values in our northern region, but Ne and Mg are enhanced above the LMC ISM, and Si is at or below it. Overall, we find enriched metals like them, even though our specific values differ. 

Based on the extent of the soft X-ray plasma and the kinematics of the surrounding gas, \cite{WChen202330DorB} reasoned that at least one SN preceded the event that produced the pulsar by $\sim5000\rm\, yr$. Additionally, \cite{YChen2006N157BChandraACISSpec} suggested that the SNR is evolving inside a superbubble already created by earlier massive-star feedback, which is consistent with the mid-infrared cavity around N157B. The short ionization timescales, the physical proximity and morphology of the shock-heated gas around PWN, and the enhanced metal abundances all indicate a recent SN explosion. Nonetheless, in an environment as densely populated with massive stars and as complex as 30 Doradus, a clean separation of the most recent SNR ejecta from previously enriched material is difficult. However, with the available Chandra data alone, it is difficult to unambiguously separate material from the most recent SN versus plasma enriched by earlier massive-star feedback. Additional observations of the complex 30 Doradus environment in the optical, near- and mid-infrared would enable additional constraints.

Recently, \cite{Townsley2024X-rayTREX30DorN157B} analyzed the same $2 \text{ Ms}$ dataset for 30 Doradus, including N157B. They modeled the combined X-ray spectrum of the SNR and the PWN as three thermal components, a power law, and roughly 10 Gaussian components representing possible CX emission lines. They also added a Fe $\rm K\alpha$ fluorescence line at $\sim 6.38 \rm keV$ that they attributed to colliding-wind binaries in NGC 2060. Their goal was to characterize the X-ray spectrum of N157B and its PWN, whereas our analysis focuses on measuring ejecta abundances in spatially selected regions north and south of the PWN. For their three thermal components, two had the same cooler temperature $kT_{1}\approx kT_{2} = 0.25~\rm keV$ and different ionization timescales (of $\tau_1 \equiv n_{\rm e} t \approx 10^{9.9}$~s~cm$^{-3}$ and $\tau_{2} \approx 10^{13.7}$~s~cm$^{-3}$). Their hotter third thermal component, with $kT_{3} \approx 0.81~\rm keV$ and ionization timescale $\tau_{3} \approx 10^{11.1}$~s~cm$^{-3}$, lies between the best-fit temperatures and ionization timescales of our northern and southern regions. Although \cite{Townsley2024X-rayTREX30DorN157B}'s spectral fitting methods and extraction regions differ from ours, this comparison is broadly consistent with a range of thermal conditions across N157B.

Unlike \cite{Townsley2024X-rayTREX30DorN157B}, we do not include Gaussian lines to account for the CX emission. Instead, we try adding a VACX component to explore the presence of CX (see Section~\ref{sec:fitsandabund}). We find no statistically significant changes in the abundances in either region with the addition of CX emission; therefore our derived metal mass ratios did not change whether CX is included. However, the northern region spectral fit is statistically improved with the addition of the VACX component, and the best-fit ionization timescale in the North is greater without CX (see Figure~\ref{fig:vacx_regions}), though the best-fit values are statistically the same.  
If CX contributes to the northern spectrum, it may alter the thermal-model ionization timescale required to reproduce the observed line strengths. However, the physical interpretation of this shift is model dependent, and the ionization timescales derived with and without CX remain consistent within their uncertainties. 
As the CX-enhanced lines are in the soft X-rays where O, Ne, and Mg lines are observed, it is important to check for the presence of CX emission to derive accurate abundances. Our work here shows that in the case of N157B, the VACX component does not impact the measured mass ratios.

\begin{table}[t]
\centering
    \setlength{\tabcolsep}{10pt}
    \begin{tabular}{l c}
    \multicolumn{2}{c}{\textbf{North Estimate Using O/Si, Ne/Si, \& Mg/Si}} \\
    \toprule
     Engine & Mass Range [$M_{\odot}$] \\
     \midrule
      N20 & $17.3-17.7$ \\
      W18 & $17.3-17.6$\\
     \bottomrule
    \end{tabular}

    \bigskip
    \begin{tabular}{l c}
    \multicolumn{2}{c}{\textbf{South Estimate Using Ne/Si \& Mg/Si}} \\
    \toprule
     Engine & Mass Range [$M_{\odot}$] \\
     \midrule
      N20 & $20.8-29.0$\\
      W18 & $20.8$ \tablenotemark{a} \\
     \bottomrule
    \end{tabular}
    \bigskip
    
    \begin{tabular}{l c}
     \multicolumn{2}{c}{\textbf{Global Estimate Using Ne/Si \& Mg/Si }} \\
    \toprule    
     Engine & Mass Range [$M_{\odot}$] \\
     \midrule
     N20 & $21.2-80.0$\tablenotemark{b}\\
     W18 & $18.5 - 21.2 $ \\
     \bottomrule
    \end{tabular}
    \bigskip
    
    \begin{tabular}{l c}
    \multicolumn{2}{c}{\textbf{Global Estimate Using Mg/Si}} \\
    \toprule
     Engine & Mass Range [$M_{\odot}$] \\
     \midrule
     N20 &  $19.4-29.6 $\\
     W18 & $18.5-21.2 $\\
    \bottomrule
    \end{tabular}
    \tablenotetext{a}{Only the $20.8\,M_{\odot}$ model progenitor mass passes the $1\sigma$ threshold.}
    \tablenotetext{b}{The best-fit range reaches up to $80\,M_{\odot}$ because the yield grid is sparse above $\sim30\,M_{\odot}$.}
    \caption{Progenitor mass ranges from the log-likelihood fit of Section \ref{sec:ccsnemodels} applied to alternative combinations of ejecta mass ratios and regions, for the N20 and W18 engines. The north fit uses $\rm O/Si$, $\rm Ne/Si$, and $\rm Mg/Si$. The south fit uses $\rm Ne/Si$ and $\rm Mg/Si$ only, since $\rm O$ was frozen there. Mass ranges are the $1\sigma$ and include the  $20\%$ systematic uncertainty.}
    \label{tab:diff_ratios_prog_mass}
\end{table}

\subsection{Constraints on the Progenitor Mass} \label{sec:disc_progmass}

To estimate the zero-age main-sequence mass of N157B's progenitor, we compare our combined ejecta mass ratios with the nucleosynthetic yields predicted by the N20 and W18 neutrino-engine prescriptions of \cite{Sukhbold2016ApJ}. As shown in Figure~\ref{fig:ccsne_nucleo_fits}, both prescriptions favor a similar progenitor mass range. The best-fit progenitor mass values at the approximate $2\sigma$ likelihood-based interval are $17.3M_{\odot}-21.6M_{\odot}$ for N20 and $17.3M_{\odot}-18.4M_{\odot}$ for W18. \cite{YChen2006N157BChandraACISSpec} inferred a progenitor mass of $\geq 20 M_{\odot}$ which is consistent with the upper end of our N20 best-fit model results.

Our slightly lower progenitor mass values arise from our different approach, the deeper Chandra observations, and comparison to more modern SN explosion models. The deeper observations allow us to fit the northern and southern regions independently, so the abundances converted to our ratios are not averaged across the remnant. Most importantly, we compare against the \cite{Sukhbold2016ApJ} models rather than older SN models for low-metallicity stars by \cite{Thielmann1996} and \cite{Woosley1995}, as previously done by \cite{YChen2006N157BChandraACISSpec}. The \cite{Sukhbold2016ApJ} models use calibrated, parameterized neutrino-engine prescriptions instead of fully self-consistent multidimensional CCSN simulations. They provide a systematic treatment of explodability within their chosen model framework, but that differs from a self-consistent prediction of explosion outcomes.
Nonetheless, our results broadly agree with \cite{YChen2006N157BChandraACISSpec}, and both studies point to a moderately massive progenitor.

Table~\ref{tab:diff_ratios_prog_mass} repeats the likelihood fit for alternative combinations of ratios and regions. 
The approximate likelihood-based intervals from the individual regions at $1\sigma$ are also broadly consistent: $17.30-17.70 \rm M_{\odot}$ (N20) and $17.30-17.60 \rm M_{\odot}$ (W18) in the north, and $20.8-29.0 \rm M_{\odot}$ (N20) and $20.8\,\rm M_{\odot}$ (W18) in the south. We find that agreement between the progenitor mass ranges found for the two regions is notable since the regions have different thermodynamic and ionization conditions and the northern fit uses all three ratios while the southern fit uses only Ne/Si and Mg/Si. However, the two estimates are not fully independent because they share several modeling assumptions and are compared with the same theoretical yield grid. The global fits excluding O/Si return higher values, $21.2-80.0\rm M_{\odot}$ (N20) and $18.50-21.2M_{\odot}$ (W18), and using Mg/Si results in slightly higher masses (N20: $19.4-29.6\,M_{\odot}$, W18: $18.5-21.2\,M_{\odot}$). The mass ranges written here are statistical only. 
The three ratios are not independent because they share a common Si denominator and are derived from fitting the spectra per region.

In Figure \ref{fig:abundances_plot} we see Mg/Si trends well with the N20 and W18 predictions at $17.3M_{\odot}-21.6M_{\odot}$, while O/Si and Ne/Si are slightly in tension. Fitting Mg/Si alone gives $19.4-29.6 M_{\odot}$ (N20) and $18.5-21.2 M_{\odot}$ (W18) at $1\sigma$ (Table \ref{tab:diff_ratios_prog_mass}). As noted in Section \ref{sec:ccsnemodels}, the tension in O/Si may partly reflect that O is constrained only in the northern region. Because the larger absorbing column density toward the south prevents a meaningful measurement of the O abundance, the adopted O/Si ratio may not represent the abundance ratio of all X-ray-emitting ejecta sampled by the two regions.

Ne is fit in both regions, so the difference could be due to natural asymmetry in SN explosions and/or differences in column density between the two regions. Among the three ratios, Mg/Si is the most internally consistent between the northern and southern regions and is less affected by soft-band absorption than O/Si. We therefore regard Mg/Si as the most reliable of the measured ratios.

The tension between the O/Si and Ne/Si ratios can also be attributed to the assumptions built into the mass conversion framework. Within a single region, the filling factor $f$, the distance, and the ionization factor cancel in a mass ratio, which is why we quote ratios rather than absolute masses. But our global ratios are formed by summing masses across the north and south before dividing, so they are only insensitive to these terms if the two regions share the same filling factor and emit the projected geometry of the remnant. Because the northern and southern regions may have different emitting volumes, filling factors, and shock histories, the assumption of identical filling factors is not necessarily true.

Resolving this tension would require constraining the southern O abundance directly, which needs higher spectral resolution and increased sensitivity at soft X-ray energies to separate the $\rm O$ lines from absorption. For example, a 3D model of the emitting volume, along with spatially resolving the yields across the remnant and ISM absorption prescriptions, would help.

Our progenitor mass result provides key insight into the red supergiant (RSG) problem. 
Direct progenitor detections have historically suggested a deficit of RSG progenitors above an initial mass of roughly $\sim16-20M_{\odot}$ \citep{Smartt12009}, although the inferred upper limit depends on the adopted stellar models, extinction corrections, and treatment of circumstellar dust. For example, \cite{Beasor2025} and \cite{Healy2025} argue that progenitor luminosities have been systematically underestimated because of circumstellar dust and that correcting for it moves the inferred masses upward and largely erases the discrepancy. Whether this gap is physical, with more massive stars collapsing directly to black holes without a bright explosion, continues to be disputed.  

Our estimate of a $17.3-21.6\, M_\odot$ progenitor sits directly at the RSG problem boundary, and we set this value using a method entirely independent of pre-explosion imaging. Instead, we estimated the explosion's nucleosynthetic yields, observed in the ejecta, rather than the luminosity of a star detected beforehand. Subject to the systematic uncertainties in abundance-based progenitor-mass estimates and CCSN yield models, N157B provides an independent example of a successful core-collapse event from a moderately massive progenitor. However, a single remnant cannot determine the frequency with which stars in this mass range explode or collapse directly to black holes. Nonetheless, this approach can be applied to other young, X-ray-bright SNRs, offering a powerful way to investigate progenitor explodability where direct imaging remains unattainable.

It is important to note that our initial mass estimate does not establish that the star was a RSG when it exploded. Massive stars with similar initial masses can end their lives as red, yellow, or blue supergiants depending on metallicity, mass loss, rotation, and binary interaction. In particular, SN 1987A demonstrates that a massive star in the LMC can undergo CC as a blue supergiant. This distinction is especially relevant because the N20 and W18 engine calibrations are based on SN 1987A progenitor models, which correspond to blue supergiant progenitors \citep{Sukhbold2016ApJ}. Establishing the progenitor's pre-SN evolutionary state would require complementary constraints on its hydrogen-rich envelope and circumstellar environment, for example through optical and infrared spectroscopy of shocked circumstellar material. Therefore, we emphasize that our result is a constraint on the initial progenitor mass, the ZAMS mass.

There are several ways to strengthen the progenitor's ZAMS mass estimate of N157B, and we present them as possible extensions of this work. We could identify regions based on X-ray, optical, and infrared observations, to differentiate between ejecta interacting strongly with the surrounding medium and undisturbed, unshocked material. Independent constraints for individual regions would be useful to test how abundances vary across N157B, enabling testing of how much mixing, shock processing, and intrinsic explosion asymmetry is present. This work would be complicated by the likelihood that different nucleosynthetic layers have experienced different reverse-shock histories and are not all observable in X-rays. 

Another next step is to constrain the progenitor mass by studying the stellar population surrounding the SNR. The local star formation history together with the age and turnoff mass of LH 99 \citep[5.7\rm Myr]{Schneider2018}, may provide an independent progenitor mass constraint. Any comparison must account for possible age spreads, uncertain association membership, and binary evolution, particularly because a strictly coeval single-star interpretation may differ from the mass range inferred from the ejecta yields.
Comparing such an estimate with the abundance-based values is particularly interesting given the varied stellar populations of 30 Doradus and the possibility of binary evolution, either of which could produce a genuine discrepancy between the two approaches. 

Finally, questions regarding whether the PWN morphology reflects pulsar motion or reverse shock interaction, whether the circumstellar structures can be attributed to the progenitor's own mass loss rather than to the 30 Doradus environment, and whether the ejecta retain evidence of a hydrogen envelope, all require additional observations and models at other wavelengths beyond X-rays. Optical and infrared spectroscopy, kinematic measurements, and different prescriptions of the emitting volume would each reveal information, and we intend to pursue these in subsequent work.

\section{Conclusions} \label{sec:conclusions}

We take advantage of the deep 2 Ms Chandra observations toward 30 Doradus to perform a detailed study of the X-ray spectra in the north and south region of the SNR N157B to constrain the progenitor's mass by comparing ejecta abundance ratios to CCSN model nucleosynthetic yields. Our main results are as follows:

\begin{enumerate}

    \item  We jointly-fit the $0.5-7.0$~keV X-ray spectra observed in $\sim 1.67\, \text{Ms}$ of Chandra data. The north and south regions are well fit by an absorbed non-equilibrium ionization plasma (\texttt{vpshock}) plus a power law from the PWN (Fig. \ref{fig:obs3_north_south_specfit}). The southern region has a column density $N_{H}^{LMC} = 2.31 \times 10^{22}\, \text{cm}^{-2}$ that is 2.8 times higher than the column density found in the northern region ($N_{H}^{LMC} = 0.83 \times 10^{22}\,\text{cm}^{-2}$). We find that both regions have ionization timescales $n_{e}\,t <10^{11}\, \text{s}\,\text{cm}^{-3}$, indicative that the plasma is in non-equilibrium ionization (see Table \ref{tab:spec_reg_results}). The SNR plasma conditions (i.e., column density, temperature, and non-equilibrium ionization state) are consistent with the SNR N157B being a young remnant.
    
    \item We convert the observed abundances to ejecta mass ratios. We find that Ne and Mg are enhanced above the LMC ISM values in both regions, while the Si is consistent with LMC ISM or slightly depleted values. O is enhanced in the north but not constrained in the south because of the higher column density in that region (see Table \ref{tab:spec_reg_results}). This shows that the thermal emission is dominated by metal-rich ejecta, consistent with a core-collapse origin.
    
    \item Comparing the global O/Si, Ne/Si, and Mg/Si mass ratios to the N20 and W18 yields, 
    we find best-fit progenitor masses of $17.7\,M_{\odot}$ (N20: $2\sigma$\,$17.3-21.6\, M_{\odot}$) and $17.5\,M_{\odot}$ (W18:\,$2\sigma \, 17.3-18.4\,M_{\odot}$). The nucleosynthetic yields of the two models broadly agree. The Z9.6 engine gives a best-fit at the upper edge of its mass range, so we exclude it. Mg/Si is the most reliable ratio, while O/Si is in tension with Ne/Si and Mg/Si, likely because O is not well constrained and because of systematic uncertainties in the emitting volume. 
    
    \item Our progenitor mass broadly agrees with the inferred $\gtrsim 20 M_{\odot}$ lower limit of \cite{YChen2006N157BChandraACISSpec}, and both point to a moderately massive progenitor rather than a low-mass star. Our estimate falls near the upper mass limit of RSG progenitors seen in direct imaging \citep{Smartt12009}, so N157B adds an independent, nucleosynthesis-based mass estimate to the discussion of whether stars in this mass range explode successfully as supernovae. 

    \item The constraints could be improved in several ways. Better constraints on the emitting volume and filling factor, for example through 3D modeling of the remnant, would reduce the systematic uncertainties in the mass ratios. Comparing to additional CCSN models that span e.g., more progenitor masses and metallicities would test how much our result depends on assumptions of \cite{Sukhbold2016ApJ}.
\end{enumerate}

\section*{Acknowledgements}

Elvira Cruz-Cruz is supported by the Presidential Fellowship at The Ohio State University. E.C.-C., L.A.L., J.A.R., and S.L., gratefully acknowledge financial support from the Heising-Simons Foundation 2026-6821.

ECC thanks her 21 nieces and nephews for their support. Like the young stars of 30 Doradus, they are the next generation of massive stars in the making.

This project used data obtained with the Dark Energy Camera (DECam), which was constructed by the Dark Energy Survey (DES) collaboration and led by Points et al. (2024) as part of DeMCELS based on observations at NSF Cerro Tololo Inter-American Observatory, NSF NOIRLab (NOIRLab Prop. ID 2018A-0909; PI: T. Puzia; NOIRLab Prop. ID 2018B-0908; PI: T. Puzia; and NOIRLab PropID 2021B-0060; PI: S. Points), which is managed by the Association of Universities for Research in Astronomy (AURA) under a cooperative agreement with the U.S. National Science Foundation. The NSF NOIRLab is operated by the Association of Universities for Research in Astronomy (AURA) under a cooperative agreement with the National Science Foundation. Parts of this research were supported by the Australian Research Council Centre of Excellence for Gravitational Wave Discovery (OzGrav), through project number CE230100016.

\textit{Software:} \texttt{CIAO} \citep[v4.14;][]{FruscioneA2006}, PyXSPEC \citep[v2.1.4;][]{Gordon2021} for XSPEC \citep[v12.14.1;][]{Arnaud1996}

\section*{\text{ORCID iDs}}

\begin{flushleft}
Elvira Cruz-Cruz\orcidlink{0000-0002-7260-8774} \href{https://orcid.org/0000-0002-7260-8774}{https://orcid.org/0000-0002-7260-8774}

Laura A. Lopez\orcidlink{0000-0002-1790-3148} \url{https://orcid.org/0000-0002-1790-3148}

Jennifer A. Rodriguez\orcidlink{0000-0003-1560-001X} \url{https://orcid.org/0000-0003-1560-001X}

Sebastian Lopez\orcidlink{0000-0002-2644-0077} \url{https://orcid.org/0000-0002-2644-0077} 

Enrico Ramirez-Ruiz\orcidlink{0000-0003-2558-3102} \url{https://orcid.org/0000-0003-2558-3102}

Katie Auchettl\orcidlink{0000-0002-4449-9152} \url{https://orcid.org/0000-0002-4449-9152}

Tyler Holland-Ashford\orcidlink{0000-0002-7643-0504} \url{https://orcid.org/0000-0002-7643-0504}
\end{flushleft}

\bibliography{n157b}{}
\bibliographystyle{aasjournalv7}

\end{document}